\documentclass[a4paper,twocolumn,11pt,unpublished]{quantumarticle}
\pdfoutput=1
\usepackage[utf8]{inputenc}
\usepackage[english]{babel}
\usepackage[T1]{fontenc}
\usepackage{amsmath}
\usepackage{amssymb}
\usepackage[numbers,sort&compress]{natbib}
\usepackage{hyperref}

\usepackage{physics}

\usepackage{tikz}
\usepackage{lipsum}

\begin{document}

\title{Optimal interferometer delays for key rate estimation in high-dimensional QKD}

\author{Roman Sola\v r}
\email{roman.solar@student.tuwien.ac.at}
\affiliation{Atominstitut, Technische Universität Wien, Stadionallee 2, 1020 Wien, Austria.}
\affiliation{qtlabs GmbH, Clemens-Holzmeister-Straße 6/6, 1100 Vienna, Austria}
\orcid{0000-0002-2445-2701}
\author{Matej Pivoluska}
\affiliation{qtlabs GmbH, Clemens-Holzmeister-Straße 6/6, 1100 Vienna, Austria}
\orcid{0000-0001-6876-2085}
\author{Marcus Huber}
\affiliation{Atominstitut, Technische Universität Wien, Stadionallee 2, 1020 Wien, Austria.}
\affiliation{Institute for Quantum Optics \& Quantum Information (IQOQI), Austrian Academy of Sciences, Boltzmanngasse 3, Vienna A-1090, Austria}
\orcid{0000-0003-1985-4623}
\author{Florian Kanitschar}
\affiliation{Atominstitut, Technische Universität Wien, Stadionallee 2, 1020 Wien, Austria.}
\affiliation{AIT Austrian Institute of Technology, Center for Digital Safety and Security, Optical Quantum Technologies, Giefinggasse 4, 1210 Wien, Austria.}
\orcid{0000-0002-9638-5691}

\maketitle

\begin{abstract}
High-dimensional quantum systems offer attractive theoretical advantages, including improved noise tolerance and potentially higher information capacity per detected system. Those advantages appear difficult to exploit experimentally because fully characterizing a high-dimensional system requires many measurement settings, and interferometric measurements become increasingly demanding as the dimension grows. However, our numerical results suggest that only a very small number of carefully chosen interferometric measurements already captures most of the obtainable asymptotic-key-rate advantage. More concretely, two carefully chosen interferometer delays capture most of the improvement. A third delay gives only a modest further gain. We show that useful high-dimensional QKD does not require anything close to full high-dimensional tomography. Our results, based on an exhaustive numerical comparison, provide a simple and experimentally relevant prescription for selecting interferometer lengths in high-dimensional protocols.
\end{abstract}

\section{Introduction}
Quantum communication is among the most mature quantum technologies, with commercial exploitation happening alongside scientific development. A key enabling technology is the ability to create entanglement between distant labs, a prerequisite for quantum key distribution \cite{Bennett_Brassard_1984, Ekert_1991}, distributed computing and other quantum communication tasks. 
The bottleneck here is the inevitable destruction of entanglement through noise, which severely limits distances and rates of established quantum communication links.
A possible mitigation measure is the use of high-dimensional entanglement \cite{Kwiat_1997, Barreiro_2005}: it comes naturally through the dominant process for creating entanglement - \textit{spontaneous parametric down-conversion} (SPDC) \cite{Harris_1967, Burnham_1970} - ideally, the key rate per detected photon pair increases logarithmically in the dimension, and most importantly, the fragility of entanglement against unwanted noise decreases with increasing dimension \cite{Ecker_2019, Bulla_2022}.
High-dimensional entanglement is typically sourced from a discretisation of a continuously entangled degree of freedom in the spatiotemporal domain, such as orbital angular momentum \cite{Fickler_2012, Maxwell_2022}, path \cite{Wang_2018, Luo_2019}, time \cite{Bavaresco_2018, Cozzolino_2019, Schneeloch_2019, Hu_2020} or frequency \cite{Olislager_2010, Ponce_2022, Chang_2026}.

Temporal entanglement, especially discretised in terms of time-bins, is one of the standard qubit technologies, as it is quite insensitive to turbulent air (in free-space links) and phase-stable over long distances in both free-space and fibre implementations. It is mostly addressed through unbalanced (Franson) interferometry \cite{Franson_1989}, routinely used in QKD labs across the globe \cite{Zhong_2015, Islam_2017, Kanitschar_2024_temporal, Schiffer_2026}.

The very same setups often already produce high-dimensional entanglement natively; it is just the fixed interferometer length that limits superposition basis measurements to a fixed delay. Together with positivity constraints on the density matrix, these fixed off-diagonal elements can actually be used to certify high-dimensional entanglement with the very same data.

But of course, the limited nature of the measurement means that the full potential of entanglement certification-enabled technologies, such as QKD, is not reached by these same setups. Scaling towards a full density matrix reconstruction, however, would require active stabilisation of $d-1$ interferometers, which for $d=100$ would mean simultaneous stabilisation of interferometers across two orders of magnitude difference in length, which is not practical and would put a high price tag on exploiting high-dimensional entanglement in this way to its fullest extent.

While $d-1$ is out of the question, especially for flexible schemes with dynamic dimensions, or just very high-dimensional encodings (which is essentially only limited by clock precision), it is not a big increase in complexity to locally have two unbalanced MZIs of different length, as achieved e.g. here \cite{Schiffer_2026}.

The big question is then: \emph{how much improvement can we expect from a few extra data points?}. And as we will show in this letter, it is a surprisingly high fraction. For realistic parameters we indeed come close to exploiting the full dimensionality while only modestly increasing the complexity of the setup. To do so, we come up with a recipe on which delays to choose, to optimally exploit high-dimensional time-bins.

\section{Setup and task}
We consider the high-dimensional QKD protocol analyzed in Ref.~\cite{Kanitschar_2024_temporal, analytic_duals}, using its entanglement-based description. In each round, a source distributes a bipartite state $\rho_{\mathrm{AB}}$ to Alice and Bob, who measure either in the computational basis or using an interferometric test measurement. Rounds in which both parties choose the computational basis provide the raw-key outcomes and determine the joint probabilities $P_{ij}=\langle i,j|\rho_{\mathrm{AB}}|i,j\rangle$. For matched interferometers with delay $k$, suitable phase-dependent
combinations of the arrival-time- and output-port-resolved coincidence
statistics estimate the real coherences
$\operatorname{Re}\langle i,i|\rho_{\mathrm{AB}}|i+k,i+k\rangle$
for the bin pairs separated by $k$; see Ref.~\cite{analytic_duals}
for the reconstruction from the click probabilities. 
Thus, a fixed delay $k$ gives access to the $k$-th off-diagonal of the real $d\times d$ matrix with entries
$C_{ij}=\operatorname{Re}\langle i,i|\rho_{\mathrm{AB}}|j,j\rangle$. The observed coherences constrain the states compatible with the measurements and are used to upper bound Eve's probability of guessing Alice's computational-basis outcome. After parameter estimation, Alice and Bob perform error correction and privacy amplification. Following Ref.~\cite{analytic_duals}, we consider collective i.i.d. attacks in the asymptotic regime and neglect finite-size effects.

Throughout, the experimental resource we optimize is the number of
distinct delay configurations. Each selected delay still requires
repeated acquisitions and several phase settings to estimate the
corresponding coherences, but these measurements do not require changing
the interferometer delay. We assign the same cost to every distinct
delay and do not model delay-dependent losses or stabilization effort.

To generate the observations used in our numerical comparison, we assume the isotropic state

\begin{equation}
   \rho_\mathrm{AB} = v\frac{1}{d}\sum_{i,j=0}^{d-1} \ket{ii}\!\bra{jj} + (1-v) \frac{1}{d^2}\mathbbm{1}_{d^2}, 
\end{equation}

where the parameter $v$ is called visibility. Thus, $v=1$ corresponds to the maximally entangled state, whereas $v=0$ corresponds to maximally mixed noise.

Since the main diagonal of the density matrix $\rho_\mathrm{AB}$ corresponds to the joint outcome probabilities in the computational basis, it can be obtained directly from the corresponding coincidence measurements, without requiring interferometric measurements. We therefore assume the main diagonal to be known throughout. The question then is, which (and how many) off-diagonals should be measured alongside it to obtain the best possible lower bound on the key rate, while taking into account the cost of measuring each additional off-diagonal. 

To compute the asymptotic key rate, we employ the dual optimization framework introduced in
Ref.~\cite{analytic_duals}.  
Following this approach, we consider the observables
\begin{equation}
\hat W_0 =
\sum_{\substack{i,j=0\\i\neq j}}^{d-1}
\ket{i,j}\bra{i,j}
\end{equation}
and, for $k=1,\ldots,d-1$,
\begin{equation}
\begin{aligned}
\hat W_k
={}& \sum_{i=0}^{d-1}\ket{i,i}\bra{i,i}\\
&-\sum_{i=0}^{d-1-k}
\Bigl(
\ket{i,i}\bra{i+k,i+k}\\
&\hspace{4em}
+\ket{i+k,i+k}\bra{i,i}
\Bigr).
\end{aligned}
\label{eq:witness}
\end{equation}

Let \(W_k\) denote the restriction of \(\hat W_k\) to the
\(d\)-dimensional subspace spanned by
\(\{\ket{i,i}\}_{i=0}^{d-1}\), identifying \(\ket{i,i}\) with
\(\ket{i}\).

The expectation value
$w_0=\operatorname{Tr}(\rho_{\mathrm{AB}}\hat W_0)
=\sum_{i\neq j}P_{ij}$ is known from the computational-basis
measurements. For the remaining observables, we use upper
bounds $w_k^U$ on their expectation values, obtained
from the measured coherences.

The dual problem of Ref.~\cite{analytic_duals} yields the following
upper bound on Eve's guessing probability. The optimization contains
\(d\) semidefinite constraints involving only \(d\times d\) matrices
and the scalar constraint \(\gamma\geq1-T\):

\begin{widetext}
\begin{equation}
\begin{aligned}
p_{\mathrm{guess}}\leq
\min_{\gamma,T,\{S_k\}}\quad&
\gamma+Tw_0+\sum_{k=1}^{d-1}S_kw_k^U\\
\mathrm{s.t.}\quad&
\gamma I_d+\sum_{k=1}^{d-1}S_kW_k
\succeq\ket{\ell}\bra{\ell},
\qquad \ell=0,\ldots,d-1,\\
&\gamma\geq 1-T,\\
&T\in\mathbb R,\qquad S_k\geq0.
\end{aligned}
\label{eq:main_cvx_problem}
\end{equation}
\end{widetext}

The reduction is detailed in Appendix~\ref{app:dual_reduction}.

To determine the upper bounds $w_k^U$, we use the matrix $C$
defined above. Since $C$ is real symmetric and positive semidefinite,
we solve the following semidefinite matrix-completion problem while
keeping the measured diagonals fixed:
\begin{equation}
\begin{aligned}
w_k^U=\max_{\tilde C}\quad&
\operatorname{Tr}(W_k\tilde C)\\
\mathrm{s.t.}\quad&
\tilde C\succeq0,\\
&\tilde C_{ii}=P_{ii},\\
&\tilde C_{i,i+z}=c_{i,z},
\quad z\in\mathcal D.
\end{aligned}
\label{eq:wk_cvx_optimization}
\end{equation}
Here, $\tilde C$ is real symmetric, $\mathcal D$ is
the set of measured delays, and
$c_{i,z}=\operatorname{Re}
\bra{i,i}\rho_{\mathrm{AB}}\ket{i+z,i+z}$
for $0\leq i<d-z$. The measured main diagonal fixes the trace of
$\tilde C$, so no additional trace constraint is required.

The resulting optimal value of
Eq.~\eqref{eq:main_cvx_problem} upper bounds Eve's
guessing probability. Using the Devetak--Winter
formula~\cite{devetak_winter} and
$H(X|E)\geq H_{\min}(X|E) = -\log_2 p_{\mathrm{guess}}$,
we obtain the asymptotic key-rate lower bound
\begin{equation}
R^\infty\geq
-\log_2 p_{\mathrm{guess}}-H(X|Y),
\end{equation}
where $p_{\mathrm{guess}}$ denotes the optimized
upper bound and $H(X|Y) = H(X, Y) - H(Y)$ is determined from the
computational-basis outcome probabilities.

\section{Data processing}

For each dimension \(d\), \(3 \leq d \leq 30\), we evaluated the asymptotic key rate for every subset of one, two, or three measured off-diagonals, always assuming that the main diagonal is known. For each subset, the key rate was evaluated on a visibility grid covering the region in which a positive key-rate bound is obtained. This yielded a key-rate curve as a function of visibility for every measurement choice.

To compare different measurement choices within the same dimension, we characterized each key-rate curve by the area under its positive part (AUC). This quantity accounts both for the magnitude of the certified key rate and for the range of visibilities over which it remains positive. For each dimension and each number of measured off-diagonals, we identify the subset with the largest area as the optimal choice.

\section{Results}
\begin{figure}[t]
    \centering
    \includegraphics[width=\columnwidth]{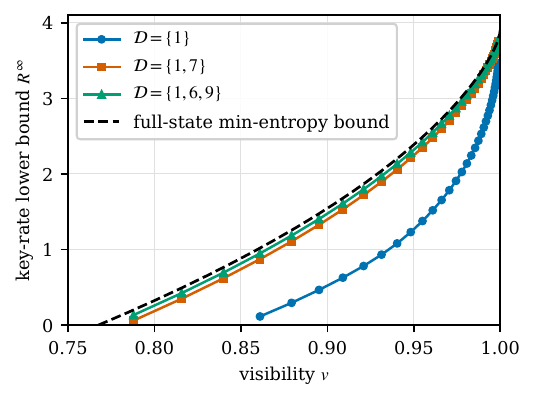}
    \caption{
    Asymptotic key-rate lower bound as a function of visibility for
    \(d=15\). The points show the numerical results for the optimal
    subsets of one, two, and three measured off-diagonals,
    \(\mathcal{D}=\{1\}\), \(\{1,7\}\), and \(\{1,6,9\}\), respectively.
    The solid lines connect the simulated points, while the black dashed
    line denotes the analytic full-state min-entropy bound. Only positive
    key-rate bounds are shown.
    }
    \label{fig:d15_key_rate_comparison}
\end{figure}

Representative key-rate curves are shown in
Fig.~\ref{fig:d15_key_rate_comparison} for \(d=15\).
The addition of a second measured off-diagonal produces the dominant improvement, whereas the third provides only a comparatively
small further gain.

Our simulations show that if only one off-diagonal is measured, the first off-diagonal is always optimal in the explored range of dimensions under the AUC criterion. Interestingly, for certain visibilities (near $v = 0.95$), the second off-diagonal gives a slightly larger key-rate bound for even dimensions $d\geq14$.

The largest improvement is obtained by adding a second measurement setting. For $3\leq d<9$, the optimal pairs consist of complementary delays of the form $\{k,d-k\}$. For $d\geq9$, the optimal pair consists of the first off-diagonal and the off-diagonal closest to half the dimension: $\{1,\lfloor d/2\rfloor\}$. The only exceptions occur at $d=27$ and $d=30$, where $\{1,9\}$ and $\{1,10\}$ marginally outperform $\{1,13\}$ and $\{1,15\}$, respectively, under the AUC criterion. Both deviations persist under alternative numerical integrations of the key-rate curves and representative calculations with substantially tighter solver tolerances. However, the absolute difference between the corresponding key-rate bounds remains below $0.005$ throughout the sampled visibility range and is therefore of little practical relevance. The simple half-dimension prescription therefore remains practically robust within the model considered here.

At sampled visibilities around $0.9$, the optimal pair retains approximately $90\%$ of the full-state min-entropy key-rate bound, and this fraction rapidly approaches unity as the visibility increases. If the middle off-diagonal cannot be measured, the off-diagonal near $\lfloor d/3\rfloor$ generally provides a robust, near-optimal fallback at high visibility, particularly in larger dimensions.

If three off-diagonals can be measured, no simple pattern for their optimal choice could be identified. Moreover, several triple configurations are nearly indistinguishable numerically. For visibilities $v\geq0.9$, the optimal triple retains more than $95\%$ of the full-state min-entropy key rate, corresponding to an improvement of a few percentage points over the best pairs. Whether the remaining improvement justifies an additional interferometer setting therefore depends on the experimental cost associated with that setting.

\begin{figure}[t]
    \centering
    \includegraphics[width=\columnwidth]
        {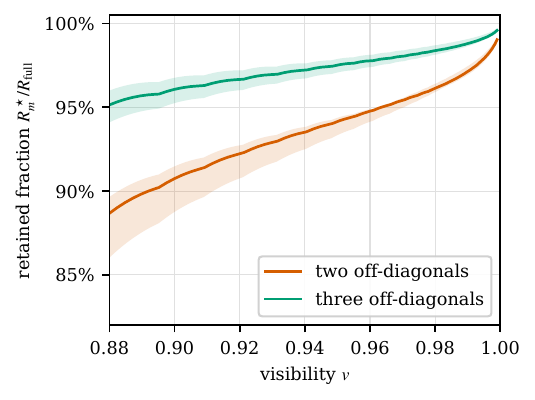}
    \caption{
    Fraction of the full-state min-entropy key-rate bound retained by
    the optimal subsets of two and three measured off-diagonals as a
    function of visibility. For each dimension and measurement budget,
    the subset is selected using the AUC criterion described in
    Sec.~3. Solid lines show the median over dimensions
    \(9\leq d\leq30\), while the shaded regions extend from the minimum
    to the maximum value over those dimensions.
    }
    \label{fig:retained_key_rate_fraction}
\end{figure}

The comparison between the two measurement budgets across dimensions is
summarized in Fig.~\ref{fig:retained_key_rate_fraction}. The decreasing
separation between the curves at high visibility illustrates the limited
additional benefit obtained from measuring a third off-diagonal.

\section{Discussion} 
High-dimensional entanglement is known to enhance both the noise tolerance and the key rate performance of QKD protocols. Most experimental platforms, most notably time-bin and frequency-bin entanglement platforms, however, cannot access arbitrary coherences or even perform mutually unbiased basis measurements, but instead measure (not necessarily next) neighbour interferences. While this approach scales well to high dimensions, the number of practically feasible measurement settings is usually very limited, and it remained unclear how to choose those interference measurements. In this work, we set out to answer this question and provide a practical design rule for experimental implementations. Most notably, we find that only two carefully designed neighbour-interferences between bins $i$ and $i+1$ and between bins $i$ and $i+\lfloor \frac{d}{2}\rfloor$ already provide enough information to certify key rates close to those using full information, and adding a third, carefully designed setting closes the gap for most practical purposes. 

Our findings are based on numerical simulations up to dimension $d=30$. While the method of Ref. \cite{analytic_duals} is computationally very efficient, our modification needs to solve $d$ optimization problems in total over matrices of size $d \times d$ - and all of that for all combinations of known off-diagonals for every dimension - cumulating in a considerable computational load. 

Given this computational cost, it is natural to ask whether a cheaper entanglement-certification criterion could be used to select close-to-optimal off-diagonals instead. We tested this using a concurrence-based lower bound on the entanglement of formation \cite{eof_concurrence_lower_bound} and fidelity-based Schmidt-number certification \cite{fidelity_to_schmidt}. A preliminary investigation of this comparison was presented in Ref.~\cite{Solar_thesis}; the calculations reported here supersede the corresponding numerical results of that study. Although the first off-diagonal is optimal under all three criteria, the optimal pairs for the two entanglement-certification criteria generally differ from those maximising the key-rate bound. These criteria therefore do not provide a reliable shortcut for selecting off-diagonals for key generation. A different, possibly tighter, key-rate analysis could nevertheless lead to a different measurement prescription.

While the design rule presented in this work marks a major step forward for practical HD-QKD systems, and indicates that hard-to-implement complete measurements such as mutually unbiased bases can be avoided without significant compromises on performance, several natural follow-up questions arise. We expect the most immediate effect of our findings for time- and frequency-bin platforms, where two interference measurement settings along with a computational basis measurement are comparably easy to implement. This motivates an experimental demonstration of our results.

The present analysis assumes an isotropic noise model, and it remains to determine whether the same design rule persists under experimentally relevant structured noise, such as dephasing, crosstalk, or mode-dependent loss. Extending the optimisation to noise models inferred from experimental data may also result in platform-specific choices of interferometer delays.

Recent advances in security proofs have evolved the security of HD-QKD protocols from the asymptotic to the finite-size regime \cite{KH_2026_composable_finite_size, Wyderka_2026}, along with a rich toolset of reduction methods \cite{Christandl_2009, Nahar_2024, Metger_2022, Arqand_2025, Arqand_2026, Kamin_2026} that allow lifting existing proof methods to coherent attacks. A natural follow-up question, therefore, is whether the observed advantages and the obtained design rule translate to the finite-size regime and coherent attacks. Intuitively, we expect an even more pronounced advantage compared to $(d+1)$-MUB protocols: for a fixed number of protocol rounds, a protocol with only three measurement settings, as proposed here, should provide more favourable finite-size behaviour and may ultimately lead to higher key rates in practical scenarios.

\paragraph*{Data and code availability.}
The source code and numerical data supporting the findings of this work are publicly available in TU Wien Research Data at
\url{https://doi.org/10.48436/pkbgw-m3682}.

\paragraph*{Author contributions.}
R.S. implemented and performed the numerical calculations, analyzed the results, and prepared the initial manuscript. All authors contributed to the conception of the study, interpretation of the results, and revision of the manuscript, and approved the final version. ChatGPT was used to assist with the exploratory analysis of the numerical simulation output and with revisions to the structure and language of the manuscript. The simulations and numerical results reported in this work were produced using the authors' research code. All AI-assisted code, analyses, and text were reviewed and independently verified by the authors, who take full responsibility for the content of the manuscript.

\clearpage
\onecolumn
\appendix

\section{Exact full-state min-entropy benchmark for the isotropic model}

\label{app:full-state-benchmark}

For comparison, we derive the min-entropy key-rate bound obtained
from complete knowledge of the isotropic state
\begin{equation}
    \rho_v
    =
    v\ket{\Phi_d}\!\bra{\Phi_d}
    +
    \frac{1-v}{d^2}\mathbbm{1}_{d^2},
    \qquad
    \ket{\Phi_d}
    =
    \frac{1}{\sqrt{d}}
    \sum_{x=0}^{d-1}\ket{xx}.
\end{equation}
We introduce the generalized Bell basis
\begin{equation}
    \ket{\Phi_{jk}}
    =
    \frac{1}{\sqrt{d}}
    \sum_{x=0}^{d-1}
    \omega^{kx}\ket{x,x+j},
    \qquad
    \omega=e^{2\pi\mathrm{i}/d},
\end{equation}
where all indices are evaluated modulo \(d\). Since
\(\ket{\Phi_d}=\ket{\Phi_{00}}\), the isotropic state has the
spectral decomposition
\begin{equation}
    \rho_v
    =
    \lambda_0
    \ket{\Phi_{00}}\!\bra{\Phi_{00}}
    +
    \lambda_1
    \sum_{(j,k)\neq(0,0)}
    \ket{\Phi_{jk}}\!\bra{\Phi_{jk}},
\end{equation}
where
\begin{equation}
    \lambda_0
    =
    v+\frac{1-v}{d^2},
    \qquad
    \lambda_1
    =
    \frac{1-v}{d^2}.
\end{equation}
A corresponding purification is
\begin{equation}
    \ket{\Psi_v}_{ABE}
    =
    \sqrt{\lambda_0}
    \ket{\Phi_{00}}_{AB}\ket{00}_E
    +
    \sqrt{\lambda_1}
    \sum_{(j,k)\neq(0,0)}
    \ket{\Phi_{jk}}_{AB}\ket{jk}_E.
\end{equation}

Suppose Alice measures in the computational basis and obtains
outcome \(x\). After tracing out Bob, Eve's subnormalized
conditional state is
\begin{equation}
    \sigma_E^x
    =
    \frac{1}{d}
    \sum_{j=0}^{d-1}
    \ket{e_{j,x}}\!\bra{e_{j,x}},
\end{equation}
with
\begin{equation}
    \ket{e_{j,x}}
    =
    \sum_{k=0}^{d-1}
    \sqrt{\lambda_{jk}}\,
    \omega^{kx}\ket{jk},
\end{equation}
where \(\lambda_{00}=\lambda_0\) and
\(\lambda_{jk}=\lambda_1\) otherwise. The different values of
\(j\) correspond to mutually orthogonal subspaces and may
therefore be considered independently.

For \(j\neq0\), we have
\begin{equation}
    \ket{e_{j,x}}
    =
    \sqrt{\lambda_1}
    \sum_{k=0}^{d-1}
    \omega^{kx}\ket{jk},
\end{equation}
and consequently
\begin{equation}
    \braket{e_{j,x'}|e_{j,x}}
    =
    d\lambda_1\delta_{x,x'}.
\end{equation}
Eve can therefore distinguish Alice's outcomes perfectly in
these \(d-1\) sectors. Their combined contribution to her
guessing probability is
\begin{equation}
    p_{\mathrm{guess}}^{j\neq0}
    =
    d(d-1)\lambda_1.
\end{equation}

In the remaining sector,
\begin{equation}
    \ket{e_{0,x}}
    =
    \sqrt{\lambda_0}\ket{00}
    +
    \sqrt{\lambda_1}
    \sum_{k=1}^{d-1}
    \omega^{kx}\ket{0k}.
\end{equation}
These states form an equiprobable geometrically uniform
ensemble. Their Gram matrix has the eigenvalue
\(d\lambda_0\) once and the eigenvalue \(d\lambda_1\) with
multiplicity \(d-1\). The square-root measurement is optimal
for geometrically uniform pure-state ensembles
\cite{EldarForney2001}. It yields
\begin{equation}
    p_{\mathrm{guess}}^{j=0}
    =
    \frac{1}{d}
    \left(
        \sqrt{\lambda_0}
        +
        (d-1)\sqrt{\lambda_1}
    \right)^2.
\end{equation}
Combining the mutually orthogonal sectors gives
\begin{equation}
    p_{\mathrm{guess}}^{\mathrm{iso}}(v,d)
    =
    d(d-1)\lambda_1
    +
    \frac{1}{d}
    \left(
        \sqrt{\lambda_0}
        +
        (d-1)\sqrt{\lambda_1}
    \right)^2.
    \label{eq:isotropic-pguess-lambda}
\end{equation}
Equivalently, substituting the eigenvalues yields
\begin{align}
    p_{\mathrm{guess}}^{\mathrm{iso}}(v,d)
    ={}&
    \frac{d-1}{d}(1-v)
    \nonumber\\
    &+
    \frac{1}{d}
    \left(
        \sqrt{v+\frac{1-v}{d^2}}
        +
        \frac{d-1}{d}\sqrt{1-v}
    \right)^2.
    \label{eq:isotropic-pguess}
\end{align}

Using the operational interpretation of the conditional
min-entropy \cite{KoenigRennerSchaffner2009}, we obtain
\begin{equation}
    H_{\min}^{\mathrm{iso}}(X|E)
    =
    -\log_2
    p_{\mathrm{guess}}^{\mathrm{iso}}(v,d).
\end{equation}
The computational-basis error rate is
\begin{equation}
    Q
    =
    \frac{d-1}{d}(1-v),
\end{equation}
and the corresponding error-correction term is
\begin{equation}
    h_d(Q)
    =
    -(1-Q)\log_2(1-Q)
    -
    Q\log_2\left(\frac{Q}{d-1}\right).
\end{equation}
The full-state min-entropy key-rate bound is therefore
\begin{equation}
    R_{\min}^{\mathrm{iso}}(v,d)
    =
    -\log_2
    p_{\mathrm{guess}}^{\mathrm{iso}}(v,d)
    -
    h_d(Q).
    \label{eq:isotropic-minentropy-rate}
\end{equation}

\section{Reduction to \texorpdfstring{$d\times d$}{d x d} dual constraints}
\label{app:dual_reduction}

The general dual problem is derived in
Ref.~\cite{analytic_duals}. Here, we show how the particular
choice of observables used in this work reduces its
$d^2\times d^2$ semidefinite constraints to the
$d\times d$ constraints in Eq.~\eqref{eq:main_cvx_problem}.
Before this reduction, the dual constraint associated with
the outcome $\ell$ reads
\begin{equation}
\begin{aligned}
&\gamma\mathbbm{1}_{d^2}
+T\hat W_0
+\sum_{k=1}^{d-1}S_k\hat W_k\\
&\hspace{3em}\succeq
\ket{\ell}\bra{\ell}\otimes\mathbbm{1}_d,
\qquad \ell=0,\ldots,d-1.
\end{aligned}
\label{eq:full_dual_constraint}
\end{equation}

Consider the orthogonal decomposition
\begin{equation}
\mathcal{H}_A\otimes\mathcal{H}_B
=
\mathcal{H}_{\mathrm{mc}}
\oplus
\mathcal{H}_{\mathrm{off}},
\end{equation}
where
\begin{equation}
\begin{aligned}
\mathcal{H}_{\mathrm{mc}}
&=
\operatorname{span}\{\ket{i,i}\}_{i=0}^{d-1},\\
\mathcal{H}_{\mathrm{off}}
&=
\operatorname{span}
\{\ket{i,j}:i\neq j\}.
\end{aligned}
\end{equation}
All operators in Eq.~\eqref{eq:full_dual_constraint} are
block diagonal with respect to this decomposition.

On $\mathcal{H}_{\mathrm{mc}}$, the operator $\hat W_0$
vanishes. Identifying $\ket{i,i}$ with $\ket{i}$, the
restriction of $\hat W_k$ is the matrix $W_k$, while
\begin{equation}
\left.
\left(
\ket{\ell}\bra{\ell}\otimes\mathbbm{1}_d
\right)
\right|_{\mathcal{H}_{\mathrm{mc}}}
=
\ket{\ell,\ell}\bra{\ell,\ell}.
\end{equation}
The restriction of Eq.~\eqref{eq:full_dual_constraint} to
this subspace is therefore
\begin{equation}
\gamma\mathbbm{1}_d
+\sum_{k=1}^{d-1}S_kW_k
\succeq
\ket{\ell}\bra{\ell}.
\label{eq:reduced_mc_constraint}
\end{equation}

On $\mathcal{H}_{\mathrm{off}}$, all $\hat W_k$ with
$k\geq1$ vanish, whereas $\hat W_0$ is the identity. In the
basis $\{\ket{i,j}:i\neq j\}$, the remaining block is
diagonal, with entries
\begin{equation}
\gamma+T-\delta_{i\ell}.
\end{equation}
Its positivity is thus equivalent to
\begin{equation}
\gamma+T\geq1,
\qquad\text{or equivalently}\qquad
\gamma\geq1-T.
\label{eq:reduced_off_constraint}
\end{equation}
Equations~\eqref{eq:reduced_mc_constraint} and
\eqref{eq:reduced_off_constraint} give precisely the
constraints in Eq.~\eqref{eq:main_cvx_problem}. The
reduction is exact and introduces no additional relaxation.

\bibliographystyle{unsrtnat}
\bibliography{mybibliography}

\end{document}